\documentclass{aa}  

\usepackage{graphicx}
\usepackage{txfonts}
\usepackage{changepage}
\usepackage{lipsum}
\usepackage{subcaption}         % necessary for continued figures, example in section 3
\usepackage{lscape}             % to rotate a single page table, example in appendix.
\usepackage{placeins}           % useful with \FloatBarrier, to keep 
\begin{document}

%%%%%%%%%%%%%%%%%%%%%%%%%%%%%%%%%%%%%%%%
% if you use custom commands in your title,
% ensure to check your title when submitting!
%%%%%%%%%%%%%%%%%%%%%%%%%%%%%%%%%%%%%%%%
\title{\texttt{\texttt{NEEDLES}}: a Sampler for Extremely Multimodal Posteriors with Application to Transit Timing Variations and Beyond}

  %\subtitle{\texttt{NEEDLES} in a haystack}

%%%%%%%%%%%%%%%%%%%%%%%%%%%%%%%%%%%%%%%%
% Please separate each author with the \and command
%
% Use the \corrauth to provide the corresponding
% author address. It will be automatically inserted as 
% footnote in the PDF output.
%
% Please DO NOT include ORCIDs next to author names.
% Instead, please provide an active address for each coauthor:
% it will be automatically extracted by EDPS editorial system, 
% and co-authors will be be able to authenticate their ORCID.
%
% Only authenticated ORCIDs will be taken into account.
% ORCIDs included here will be removed.
%%%%%%%%%%%%%%%%%%%%%%%%%%%%%%%%%%%%%%%%

   \author{Sheng Jin\inst{1,2}\corrauth{jins@ahnu.edu.cn}        % use \corrauth for the corresponding author
        \and Mehdi Naqir\inst{1,2}
        \and Hong-Fei Jia\inst{1,2}
        \and Jian Jiao\inst{1,2}
        \and Dong-Hong Wu\inst{1,2}
        \and Ruoxi Zhang \inst{1}
        }

   \institute{School of Physics and Optoelectronics, Anhui Normal University, Wuhu  241002, China \and Center for Astrophysics and Astronomical Technology, Anhui Normal University, Wuhu 241002, China}

   \date{Received September 30, 20XX}

% \abstract{}{}{}{}{}
% 5 {} token are mandatory
 
  \abstract
   {Transit timing variations are well known to be difficult to fit due to the extremely multimodal posteriors in high-dimensional parameter space. The challenging geometry of these complex distributions requires a new sampling algorithm capable of identifying widely separated modes.}
   {This paper aims to develop an effective sampling algorithm that can easily handle the fitting of spiky multimodal distributions in high-dimensional parameter space, and provide the community with easy-to-use code.} 
   {The \texttt{NEEDLES} algorithm defines a constant set of proposal sizes. By periodically oscillating the proposal sizes of parallel chains, it can explore the vicinity of a local mode in detail while still retaining the ability to jump out of a local mode when another prominent mode is found.}
   {We demonstrate the effectiveness of the \texttt{NEEDLES} algorithm using both transit timing variation data, where the parallel samplers can locate several global modes in a single run, and radial velocity data, where all chains reach the same global mode and provide the Gelman–Rubin convergence diagnostic.}
   {The \texttt{NEEDLES} code provides an effective tool for exploring high-dimensional multimodal distributions with spiky modes, which represent the worst-case scenario for sampling target functions. 
   In such cases, it can locate multiple modes in a single run, making it an effective tool for collecting results from different runs to study the statistical behavior of the posterior modes. 
   On the other hand, for unimodal target distributions, it can locate the mode using parallel chains while simultaneously providing the Gelman-Rubin convergence diagnostic.
   This algorithm can be applied to a broad range of applications in astronomy and astrophysics.}


\titlerunning{Needles MCMC}
\authorrunning{Jin et al.}
\maketitle
\nolinenumbers

%%%%%%%%%%%%%%%%%%%%%%%%%%%%%%%%%%%%%%%%%%%%%%%%%%%%%%%%%%%%%%

\section{Introduction}
\label{sec:intro}

The transit method has contributed to most exoplanet discoveries, particularly due to the successful Kepler and TESS missions \citep{Borucki2010,Ricker2015}.
For the majority of transiting exoplanets that lack radial velocity observations, their planetary masses cannot be derived because the transit method only constrains the planetary radius and orbital period.
Fortunately, in transiting multiplanetary systems, gravitational perturbations from additional planets---which may or may not themselves transit---can induce dynamical effects that manifest as transit-timing variations (TTVs) \citep{Miralda2002,Agol2005,Holman2005}. 
Specifically, gravitational perturbations from planetary companions cause the planetary orbits to deviate slightly from the ideal Keplerian motion that would occur if the system contained only the host star and a single planet.
TTVs are widely used as an effective method to detect potential planetary candidates in transiting systems \citep{Ballard2011,Fabrycky2012,Ford2012,Steffen2012,Steffen2013,Xie2013,Yang2013,Gillon2017,Wu2023,Sun2025}, as well as to constrain planetary masses, a critically important parameter for exoplanet characterization \citep{Nesvorny2009,Holman2010,Cochran2011,Lithwick2012,Wang2018,Wu2018}.

However, mass determination using TTVs is well known to be time-consuming due to the large number of orbital integrations required in Bayesian inference, which faces the challenge of likelihood calculation in a high-dimensional posterior parameter space when using Markov Chain Monte Carlo (MCMC) samplers \citep{Carter2012,Jontof2016,Tuchow2019}.
Moreover, the posterior distribution of the TTVs solution is known to be both multimodal and lacking smoothness \citep{Veras2011,Ballard2011,Lithwick2012,Boue2012,Schmitt2014,Chen2024,Yahalomi2026,Lammers2026,Jin2026}. 
As an alternative, machine learning methods---although capable of accurately estimating planetary mass from TTVs \citep{Pearson2019,Chen2024,Ikhsan2026}---merely locate one peak in the full posterior space, as shown in existing publications.
Consequently, due to the multimodal nature of TTVs posteriors, these methods still lack convincing assurance that they can provide all possible TTVs solutions, and training them to identify multimodal TTVs solutions is indeed difficult.

Due to the combination of these challenges, TTVs mass determination raises questions about its correctness and validity.
For example, \citet{Jin2026} show that even for the Kepler-9 system---which has the highest-quality TTVs data---the planetary masses can still vary over a large range due to the multimodal nature of the posteriors: the mass of Kepler-9 b can range from 31.6 to 47.1 $M_{\oplus}$, while that of Kepler-9 c ranges from 21.8 to 32.3 $M_{\oplus}$.
\citet{Lammers2026} systematically reassessed all 12 non-transiting planets that were previously claimed to have been uniquely characterized using TTVs. 
They show that most of these planets admit multiple viable solutions involving very different perturbing planets
at different orbital locations
, demonstrating the difficulty of achieving unique solutions in TTVs inversions.

Hence, the posterior distributions derived from TTVs analyses require thorough examination to enable a robust scientific characterization of transiting multi-planet systems.
Furthermore, the challenges inherent to TTVs inversions demand efficient tools that can quickly find solutions and identify multimodal solutions, rather than being confined to the vicinity of a single local mode, as is typical of the unimodal solutions for planetary masses retrieved in existing publications.
For example, traditional Bayesian fitting using the affine invariant ensemble MCMC sampler emcee \citep{Foreman2013}, differential evolution MCMC (DEMCMC) \citep{Ter2006},  and Hamiltonian Monte Carlo code have demonstrated effectiveness at finding a single solution \citep{Tuchow2019}, but their ability to recover multimodal solutions from TTVs  has not been validated in existing publications.
Machine learning methods also struggle with multimodal posteriors; training a neural network that can discover all viable TTVs solutions remains very challenging.
In this context, an efficient algorithm capable of locating potential multimodal posterior peaks across the full TTVs parameter space is needed.

In this work, we introduce an open-source code, \texttt{NEEDLES}\footnote{We call the algorithm \texttt{NEEDLES} because it addresses the challenge of locating extremely sharp peaks in high-dimensional spaces. The task is the proverbial needle in a haystack---or, as the Chinese idiom has it, a needle in the ocean---but with the added difficulty of finding not one, but many.}, designed to address the multimodal nature of TTVs posteriors. 
\texttt{NEEDLES} implements a parallel search algorithm that dynamically adjusts its proposal step sizes at different cadences, enabling multiple parallel MCMC samplers to escape local modes and reach several better global modes within a single run.
For the TTVs fitting model, we provide a native high-precision Runge–Kutta–Fehlberg 7(8) (RKF78) N-body integrator by default \citep{Jia2026}.
The \texttt{NEEDLES} code can also be interfaced with the faster \texttt{TTVFast} integrator \citep{Deck2014}, which is approximately 2–3 times faster than our RKF78 implementation.
We tested the performance of \texttt{NEEDLES} on the Kepler-9 TTVs dataset, demonstrating that in a single run, it can reliably identify approximately 3–6 widely separated modes using 15 parallel threads, with 4,000,000 main-chain iterations per thread.

This paper is organized as follows. Section \ref{sec:alg} describes the parallel searching framework of \texttt{NEEDLES} and its oscillating-proposal algorithm, developed specifically for TTVs fitting.
Section \ref{sec:results} presents the fitting results for the TTVs of the Kepler-9 system.
It also provides a detailed analysis of a representative run and aggregate results from a group of runs with different initial random seeds; this section serves as an example of extremely multimodal targets.
Section \ref{sec:rv} provides the fitting results for
the radial velocities (RV) of 51 Pegasi b. 
Using the results obtained from parallel chains in a single run, it highlights the code’s  ability to conduct convergence diagnostics concurrently for unimodal targets.
Section \ref{concl} provides a brief summary.

\section{Algorithm Design and Implementation}
\label{sec:alg}

In this section, we first discuss the challenges encountered during our TTVs fitting experiments and explain why traditional sampling algorithms fail on such extremely multimodal distributions. 
We then introduce in detail our parallel searching MCMC algorithm, which dynamically adapts the proposal distributions of the parallel chains by periodically switching among a predefined set of proposal sizes.

\subsection{Failure of Traditional Sampling Techniques}

In our initial attempts to fit the TTVs curves, the Automatic Parallel Tempering MCMC (APT-MCMC) code \texttt{Nii-C} \citep{Jin2022,Jin2024} performed poorly. In the case of TTVs fitting for the Kepler-9 system, a reasonable fit could only be obtained by restricting the prior ranges to narrow intervals centered on previously reported solutions \citep{Dreizler2014,Wang2018,Borsato2019}. 
Under these tight priors, the sampler appeared to converge to a 
unique mode comprising the 
set of parameters 
that agrees with these previous work, and the fit 
was validated by the excellent agreement between the model TTVs and the observed Kepler data.
However, 
when we relaxed the priors to the broader ranges typically used in astrometric fitting \citep{Jin2024,Jia2026}, APT-MCMC failed to produce converged results.

Moreover, it is noteworthy that the mean values and standard deviations derived from the three previous fitting studies do not agree well: the three means do not overlap within their respective standard deviations \citep{Dreizler2014,Wang2018,Borsato2019}.
After a detailed investigation, we infer that the solution space is not unimodal, contrary to what the previous three fitting works suggested.  In this context, the main reasons we cannot obtain converged results when using broader prior ranges are as follows.

\begin{figure}[!ht]
 \centering
 \includegraphics[width=\hsize]{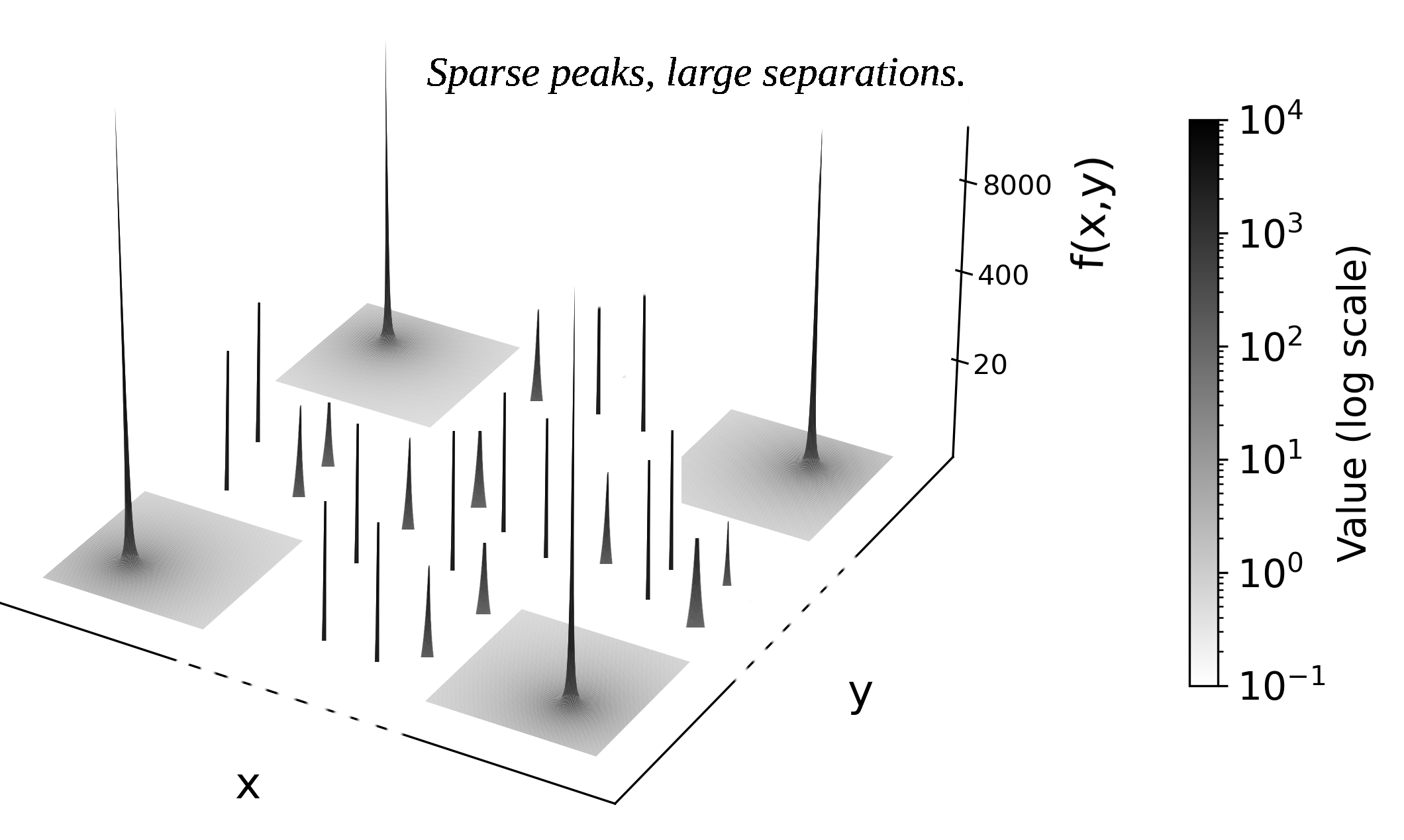}
 \caption{
 An illustrative example of a 2D multimodal distribution. It contains many local modes separated by large distances, along with globally prominent modes that are also widely separated, with local modes of varying magnitudes in between.}
 \label{fig1}
\end{figure}

\begin{figure*}[!ht]
   \centering
   \includegraphics[width=\hsize]{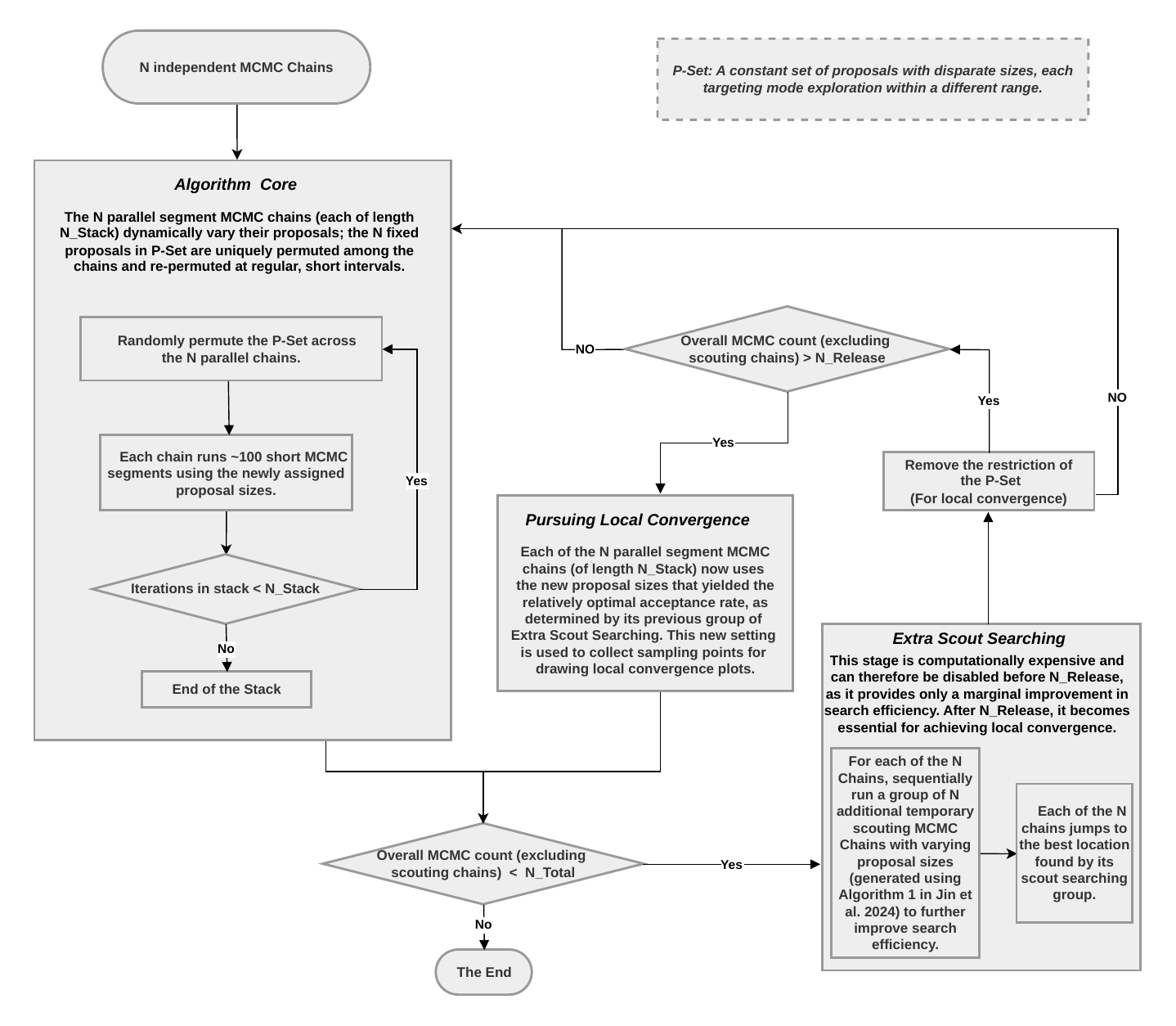}
      \caption{The \texttt{NEEDLES} algorithm for finding multiple global modes in extremely multimodal distributions.}
         \label{fig2}
\end{figure*}

\begin{enumerate}[\Roman*.]

    \item \textbf{Failure of Autotune}: One of the core techniques in the \texttt{Nii-C} code is the autotuning of proposal scales for all parameters during the burn-in stage. This technique is designed to maintain near-optimal acceptance rates as the chains drift toward the global mode. 
    However, in TTVs fitting, the posterior is highly multimodal \citep{Yahalomi2026,Lammers2026,Jin2026}, and the modes—both local and global—are extremely sharp and spiky \citep{Veras2011,Jin2026}.
    When autotuning is enabled, the algorithm continuously reduces the proposal sizes, causing the chains to rapidly shrink their step sizes and become trapped in local extrema, from which they cannot escape.
    As a result, when autotune is enabled, APT-MCMC typically becomes stuck in local modes, especially when wide prior ranges are used.

    \item \textbf{Failure of Parallel Tempering}: 
    Another key technique implemented in \texttt{Nii-C} is parallel tempering, which enables cold chains to escape local modes through Metropolis swaps with hot chains \citep{Kirkpatrick1983,Jin2024}. Although this approach works well for astrometric fitting, it fails for TTVs fitting.
    In our experiments with APT-MCMC, regardless of how smoothly the temperature ladders were constructed, chains at different temperatures quickly ceased swapping 
    soon after the start of an MCMC run
    Consequently, the tempered chains provided no useful information to the cold chain targeting the target posterior. 
    The lack of swaps rendered parallel tempering ineffective, turning it into a pure waste of computational resources.
    The failure arises because the TTVs posterior is highly multimodal, featuring extremely sharp and widely separated modes. In such cases, increasing the temperature (which flattens the target distribution) causes the narrow modes to lose probability mass very rapidly. As a result, hot chains rarely visit these sharp peaks---effectively behaving as if the narrow modes do not exist---thereby breaking the communication along the temperature ladder \citep{Woodard2009}.

\end{enumerate}

Figure \ref{fig1} presents an illustrative example of the challenges faced by the APT-MCMC algorithm in an easy  two-dimensional (2D) parameter space,
where sharp global modes are distributed in the corners, with sharp local modes of varying magnitude located between these global modes.
In simpler cases such as the Rastrigin function shown in \citet{Jin2024}, where local modes decrease gradually in magnitude between the global modes, sampling experiments using APT-MCMC can still obtain globally converged results.
However, in the case of Figure \ref{fig1}, 
which we call extremely multimodal distributions, 
the effectiveness of APT-MCMC is determined by the distance between the modes, as indicated by the dashed line sections on the $x$ and $y$ axes in Figure \ref{fig1}. If the separation becomes large, APT-MCMC will become ineffective.

To adequately sample these extremely sharp peaks with a standard MCMC algorithm that preserves Markovian property,
very small proposal scales are necessary to maintain a reasonable acceptance rate. This holds whether one uses a fixed proposal size or a predefined sequence of proposal kernels; the latter defines a time-inhomogeneous Markov chain whose Metropolis–Hastings kernels still leave the target distribution invariant, guaranteeing theoretical convergence.
This allows the chain to accumulate sufficient samples near each posterior mode, but prevents it from escaping that mode and efficiently exploring and discovering other, distant global modes. 
Conversely, using large proposal sizes to traverse the widely separated modes results in extremely low acceptance rates due to the spiky nature of the peaks, making it impossible to accumulate enough samples around any individual mode.

\subsection{Parallel Oscillating Proposals}

From the above discussion, to successfully locate the multiple modes shown in Figure \ref{fig1}, the MCMC sampler must satisfy two conflicting requirements: it must adopt prohibitively small step sizes to investigate in detail the region around a local spiky mode, and at the same time, it must employ relatively large step sizes to
avoid overlooking additional modes in the solution space.
In fact, the TTVs posterior presents a far greater challenge than Figure \ref{fig1} would suggest, as it involves both a larger number of modes and a higher parameter dimension.

Figure \ref{fig2} presents our \texttt{NEEDLES} algorithm, which addresses these challenges through specially designed techniques.
These techniques are ranked based on their effectiveness in handling extremely multimodal distributions, as follows.

\begin{enumerate}[\Roman*.]

    \item \textbf{P-Set}: The core algorithm of \texttt{NEEDLES} MCMC defines a constant P-Set containing proposals of disparate sizes, each targeting mode exploration within a different 
    effective search
    range.
    The P-Set is a predefined set of values that determines the ratio of proposal sizes to the full prior ranges for all parameters.
    Currently, for TTVs fitting we use a total of 15 parallel MCMC chains; thus, we define a P-Set of 15 ratios: (0.01, 0.005, 0.002, 0.001, 3e-4, 1e-4, 5e-5, 2e-5, 1e-5, 3e-6, 1e-6, 3e-7, 1e-7, 3e-8, 1e-8). For example, if one chain is temporarily assigned a P-Set value of 0.005, this means the chain is sampling with a proposal configuration in which the Gaussian proposal size for each parameter is 0.005 of that parameter's entire prior range.
    Another effective P-Set for 7 parallel chains, intended for computers with fewer CPU threads, uses the ratios of (0.005, 0.0005, 0.0002, 3e-6, 1e-6, 3e-7, 1e-7) relative to the prior ranges.

    We also divide the parallel chains into short segment chains. As the sampling process starts, the parallel segment MCMC chains dynamically vary their proposals 
    by being randomly assigned to one of the P-Set values;
    that is, the fixed proposal ratios in the P‑Set are uniquely permuted among the chains and re‑permuted at regular, short intervals, acting like oscillating proposals in cadence. 
    This allows the chains to jump in and out of different modes and to search for better modes across different effective search ranges.

    This technique effectively solves the \textbf{Failure of Autotune} (each chain keeps decreasing its proposal sizes around local spiky modes and becomes trapped in a local mode). With the constant P-Set, the chains can explore the vicinity of a local mode in detail while still being able to jump out of a local mode when another prominent mode is found.
    
    The robustness of this technique can be explained by parameter sensitivity: as shown by \citet{Jin2024}, the sensitivity of posteriors t doifferent parameters can vary by several orders of magnitude.
    Within each short chain segment, the underlying idea is to use the P-Set to adjust the proposals for all parameters simultaneously---setting the proposal width of parameter $j$ as $s  (\theta_{j,max}-\theta_{j, min})$, where $s$  is the P-Set factor assigned to that chain in the segment. 
    Because different model parameters are sensitive at different relative proposal sizes compared with their full prior ranges \citep{Jin2024}, our algorithm oscillates the proposal scales in the normalized parameter space. 
    This dynamically changes each segment chain’s effective search range, helping to match appropriate search scales to different parameters across segment chains.

    \item \textbf{Parallel Chains}: Although the oscillating proposals are effective in finding global modes, a single chain is not always successful in locating a global mode in extremely multimodal, high-dimensional distributions such as TTVs posteriors.
    \texttt{NEEDLES} runs several parallel MCMC chains to increase the probability of finding global modes.
    In our numerical experiments fitting the TTVs of the Kepler-9 system using 15 parallel chains, a typical run with 15 parallel-searching chains recovers 3-6 distinct global modes in $\geq$ 4,000,000 main-chain iterations per chain.
    Because the \texttt{NEEDLES} algorithm is stochastic, a small fraction of these runs find as many as eight modes, and a small minority find none.

    \item \textbf{Scout Searching}:  Since the P-Set uses constant ratios to determine proposal sizes, to further enhance its search capability across wider effective search ranges, \texttt{NEEDLES} can set up additional parallel scout-searching chains with more proposal size options.
    In practice, between different MCMC stacks of typically 5,000 or 10,000 iterations, for each of the parallel chains, we sequentially run a group of additional temporary scouting MCMC chains with temporarily generated proposal sizes (generated using Algorithm 1 in \citet{Jin2024}) to further improve search efficiency.
    At the end of the additional scout-searching groups for each main parallel chain, the chain jumps to the best location found by its scout-searching group.
    
    Currently, in our TTVs fitting model using 15 parallel chains, we set a scouting stage of $100 \times 13 \times 15$ iterations per chain between adjacent stacks. That is, we sequentially loop over the 15 parallel chains and, within each chain, over the 13 parameters, running 15 parallel scouting chains of 100 MCMC iterations per parameter.
    Thus, in our default model, which sets up a total 4,000,000 MCMC iterations per chain with a stack size of 5,000 MCMC iterations,
    There are an additional 15,600,000 scout-searching MCMC iterations per chain that are not counted toward the total MCMC iterations. 
    Because the additional short scouting-search MCMC chains accumulated over the whole run can exceed the total length of the main MCMC chains, they can impose a significant computational burden.
    Fortunately, this extra scouting-search stage provides only a marginal improvement in search efficiency, so it can be switched off to reduce computational cost and thus the overall TTV fitting runtime.
  
    \item \textbf{Subsequent Autotuning}: \texttt{NEEDLES} MCMC is effective  at exploring multiple global modes, but its drawback is that it loses the Markovian property by constantly changing proposal sizes, implying that local convergence cannot be achieved.
    We accept this trade-off because 
    finding more 
    global modes is more important than certifying local convergence, as this can 
    provide us valuable information 
    about the global distribution of the posterior modes.
  
    To adequately investigate the posterior distribution around a local mode, \texttt{NEEDLES} includes an additional late-time autotuning stage designed to find an optimal combination of proposal sizes for all model parameters.

    This autotuning stage is optional and is activated only when the local posterior around a mode is required. When enabled, it begins
    after sufficiently long MCMC runs---typically beyond 2,000,000 or 3,000,000 iterations in TTV fitting---by which point several parallel chains have located globally prominent modes and no longer escape from them. 
    During autotuning, \texttt{NEEDLES} removes the restriction of the P-Set and autotunes the proposal sizes using Algorithm~1 of \citet{Jin2024} to increase the acceptance rates around the modes.

    \item \textbf{Final Posterior Sampling}:
    Then, after an adequate autotuning stage---typically 500,000 to 1,000,000 or more MCMC iterations---we stop the autotuning and fix the proposal sizes of all model parameters for all parallel chains. We then continue running the parallel chains long enough to accumulate sufficient sampling points to produce locally converged results.
   
\end{enumerate}

The core techniques described above constitute the main building blocks of the diagram shown in Figure \ref{fig2}, and they are implemented by restructuring the \texttt{Nii-C} MCMC framework \citep{Jin2024} into the new \texttt{NEEDLES} code\footnote{https://github.com/shengjin/needles.git}.

\subsection{Distant Two-Gaussian Tests}
\begin{figure*}[!htp]
   \centering
   \includegraphics[width=\hsize]{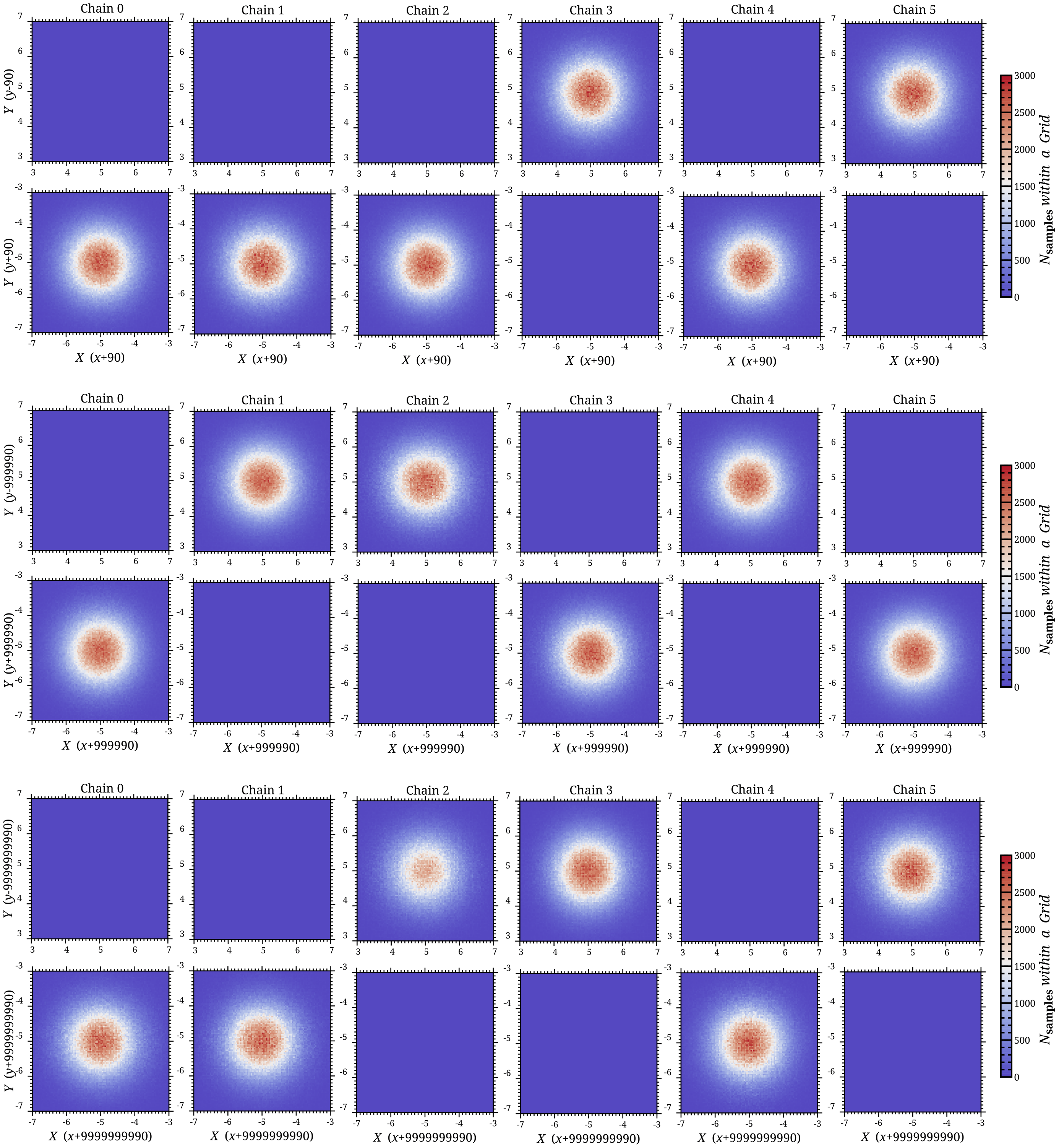}
      \caption{
      Testing the \texttt{NEEDLES} algorithm on a two-dimensional two-Gaussian distribution for three cases with different separation distances.
      Each pair of rows (an upper row and a lower row) shows the statistics on the accepted sampling counts, for all six parallel chains in a \texttt{NEEDLES} run, in the two corner regions around the two Gaussian peaks.
      In all three cases, both peaks are discovered by more than one chain.}
         \label{fig3}
   \end{figure*}

The \texttt{NEEDLES} algorithm is, in essence, a swarm of independently searching MCMC chains designed specifically to escape local extrema and explore higher modes.
It is, in any case, a stochastic algorithm. Before applying it to real-world problems, we test it here on widely separated two-Gaussian functions.

\begin{equation}
\log p_1
= -\frac{(x-M_{x1})^2+(y-M_{y1})^2}{2\sigma^2},
\end{equation}
\begin{equation}
\log p_2
= -\frac{(x-M_{x2})^2+(y-M_{y2})^2}{2\sigma^2},
\end{equation}
\begin{equation}
f(x,y)
= \log\!\left(e^{\log p_1}+e^{\log p_2}\right),
\end{equation}

It is a two-Gaussian distribution centered at \((M_{x1},M_{y1})\) and \((M_{x2},M_{y2})\), with common variance parameter \(\sigma^2\) in the \(x\)-\(y\) plane. The larger the distance between \((M_{x1},M_{y1})\) and \((M_{x2},M_{y2})\), the more widely separated the two Gaussian peaks are. We use \(\sigma^2 = 0.5\) and test three cases:
\begin{enumerate}
    \item \((M_{x1},M_{y1})=(99,99)\) , \\ \((M_{x2},M_{y2})=(-99,-99)\);
    \item \((M_{x1},M_{y1})=(999999,999999)\) , \\ \((M_{x2},M_{y2})=(-999999,-999999)\);
    \item \((M_{x1},M_{y1})=(9999999999,\,9999999999)\) , \\\((M_{x2},M_{y2})=(-9999999999,\,-9999999999)\).
\end{enumerate}

Using the same initial configuration, we run the Needles algorithm to sample the three cases. Six independent MCMC chains are set up with a P-Set of (0.1,1e-3,1e-5,1e-7,1e-9,1e-11). Each chain runs for 10,000,000 iterations; the parallel searching, scout searching, and final auto-tuning stages end at iteration 5,000,000, after which the remaining 5,000,000 iterations are used to recover the two-Gaussian distributions.

Figure~\ref{fig3} summarizes the sampling results for these three cases and shows the counts of accepted samples around the two Gaussian peaks for all six chains. 
Unlike other MCMC algorithms that aim to investigate global distributions, the \texttt{NEEDLES} algorithm tends to investigate the local regions around different modes that are globally prominent, with each independent chain focusing on only a single mode. 
Hence, as shown in Figure~\ref{fig3}, each  chain investigates only one Gaussian peak at one corner, having reached that corner at random, leaving the corner of the other Gaussian peak unvisited. 
The global exploration capability of the \texttt{NEEDLES} algorithm can only be achieved through cooperation among parallel independent chains. 
Since the two-Gaussian test has only two peaks and we set up six parallel chains, both Gaussian peaks are adequately sampled in all three cases by different chains.

One point to note is the design of the P-Set. In this two-Gaussian test, it is successful because the upper and lower limits of the P-Set, \(0.1\) and \(10^{-11}\), are large enough to fully investigate the entire prior range and small enough to explore in detail the local region of a single peak.
The upper limit is typical. 
For real applications, we should always set a sufficiently small lower limit to accommodate potentially very sharp extremal regions.

Another point to note is the stochastic nature of the \texttt{NEEDLES} algorithm. 
All three test cases involve six chains investigating two peaks, so the two peaks in each case are explored by more than one chain. 
Nevertheless, the stochastic nature is evident: in the first case, four chains reached one peak and two chains reached the other. 
Suppose there are more globally prominent peaks. When the number of peaks equals or even exceeds the number of parallel chains, the \texttt{NEEDLES} algorithm cannot guarantee that all global peaks will be discovered. 
In such extreme multi-modal cases, besides increasing the number of parallel chains, a necessary strategy is to run many \texttt{NEEDLES} runs with different initial random seeds to discover more global modes. 
Subsequently,  by analyzing statistics of the discovered modes---for example, whether every global mode is discovered multiple times by different chains, either within a run or across different runs---we can gradually gain a global understanding of the target, 
although a proof of global exploration can never be obtained in extremely multimodal cases with a large number of globally prominent modes, such as TTVs fitting.
Our numerical experiments on the Kepler-9 system discovered dozens of modes; this is also the case for single-TTVs systems suggesting hidden planets, such as Kepler-88 and KOI-419 \citep{Lammers2026}, which we do not show here but will present in detail in a following paper.

These two-Gaussian tests serve only as a validation of the algorithm. In fact, two-dimensional distributions with just two peaks are easily handled by APT-MCMC algorithms \citep{Jin2024}, even in the test case with maximal separation. The true challenge lies in the extremely multi-modal distributions shown in Figure \ref{fig1}, where, in addition to globally prominent peaks that are sparsely distributed, numerous local peaks of varying magnitudes reside between them.  The TTVs fitting problem is one such extremely multi-modal case; we will demonstrate the ability of \texttt{NEEDLES} to solve it in Section \ref{sec:results}.

\section{Multi-modal target: TTVs Fitting}
\label{sec:results} 

The \texttt{NEEDLES} algorithm was primarily developed for TTVs fitting, with its effectiveness first demonstrated through such applications. Here, we present results from a representative run that fits the TTVs of planets b and c in the Kepler-9 system, 
followed by a group of runs fitting the Kepler-9 system and their aggregate results, along with a detailed analysis of the behavior of the MCMC chains.

\subsection{TTVs Calculation}

\begin{figure}[ht!]
 \centering
 \includegraphics[width=\hsize]{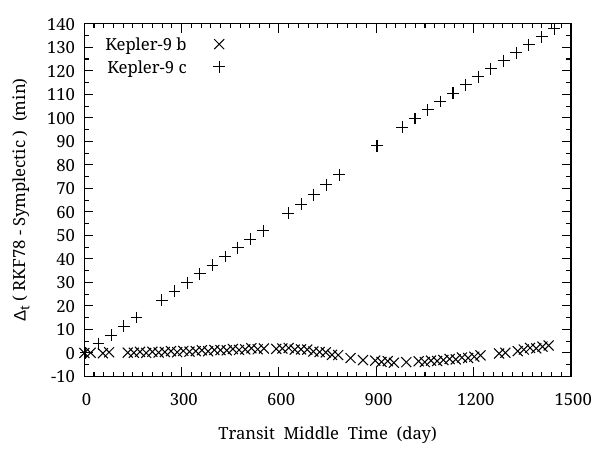}
 \caption{Difference in transit middle times between the RKF78 integrator (\texttt{Nii-body}) and the Symplectic integrator (\texttt{TTVFast})
 over the 4.2‑year Kepler observation baseline. 
 }
 \label{fig4}
\end{figure}

To simulate the TTVs of a specific system, we use the RKF78 N-body integrator implemented in the \texttt{Nii-body} code \citep{Jia2026}, rather than the symplectic integrator \texttt{TTVFast} \citep{Deck2014} previously used in \citet{Jin2026}.
We adopt RKF78 direct N‑body integrator because 
previous studies have shown that, on short timescales (within a few thousand orbits), the RKF78 integrator often achieves higher precision than standard symplectic integrators \citep{Hernandez2020}. 

Moreover, we found there are significant differences 
between the transit middle times computed using the RKF78 and symplectic integrators. 
Figure~\ref{fig4} compares the transit middle times of Kepler‑9 b and c computed with the two integrators over the 4.2‑year Kepler observation baseline. 
While the accumulated difference for Kepler‑9 b remains within 10 minutes, the difference for Kepler‑9 c reaches up to 140 minutes
at the end of the 4.2-year integration.

Moreover, the updated version of the \texttt{Nii-Body} code achieves a $\sim$  7-fold speed-up over the original version introduced by \citet{Jia2026}, so that its RKF78 integrator is now only $\sim$ 2–3 times slower than \texttt{TTVFast}, making it feasible for TTVs fitting.
Hence, to obtain better accuracy in the TTVs calculations without sacrificing too much computational speed, 
we use the RKF78 N-body integrator implemented in \texttt{Nii-Body} to compute the transit mid-times in this work.

\subsection{Chain Evolution of a Representative Run}
\label{chainEvo}
\begin{figure*}[!htp]
   \centering
   \includegraphics[width=\hsize]{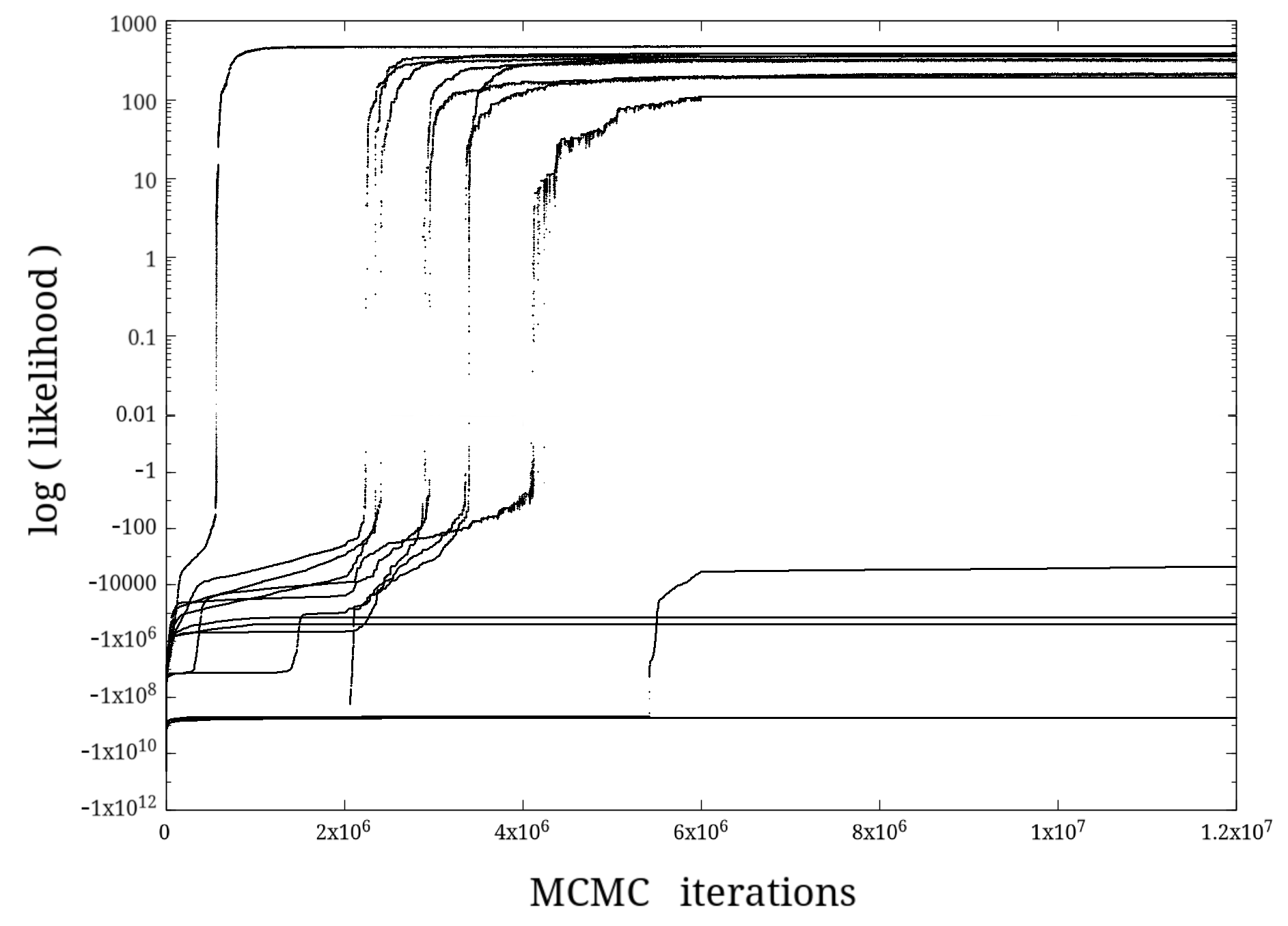}
      \caption{    
            Evolution of the log-likelihood for the 15 parallel MCMC chains from a representative \texttt{NEEDLES} run. 
	    All chains reach local modes, visible as plateaus where the log-likelihood shows no obvious increase and remains approximately constant.
	    These local modes, i.e., the plateau regions, can differ in magnitude by up to $10^{12}$, consistent with the illustrative example of a extreme multi-modal distribution in Figure \ref{fig1}.
 }
         \label{fig5}
   \end{figure*}

To demonstrate how \texttt{NEEDLES} sampling performs on the TTVs fitting problem, we first fit the TTVs of the Kepler-9 system  \citep{Holczer2016} using 15 parallel chains, each with 12,000,000 iterations in the main chain and  an additional of 46,800,000 extra scouting search iterations. This configuration takes about 11 days on an Intel i7-1360P CPU, with an RKF78 integration error tolerance of $1\times10^{-14}$. 

In this test, we set up 15 parallel search chains and adopt a P-Set of proposal scales with values (0.01, 0.005, 0.002, 0.001, 3e-4, 1e-4, 5e-5, 2e-5, 1e-5, 3e-6, 1e-6, 3e-7, 1e-7, 3e-8, 1e-8), 
representing the ratios of the Gaussian proposal scales to the prior ranges of the model parameters.
The prior ranges are set to be the same as those presented in Table 1 of \citet{Jin2026}. The only difference here is that we use the RKF78 integrator of \texttt{Nii-body} rather than the symplectic integrator of \texttt{TTVFast}.

We record the behavior of these chains in this run.
Figure~\ref{fig5} shows the evolution of the log-likelihood for the 15 independent parallel MCMC search chains over the 12,000,000 main MCMC iterations (note that we do not plot the additional scouting search iterations).
The log-likelihood is computed by comparing the observed mid-transit times of Kepler-9 b and c with the theoretical predictions for each set of model parameters visited along the MCMC chain.
As the chain evolves, the log-likelihood increases, indicating an improved fit and a move toward a better parameter location.
For the Kepler-9 system, a log-likelihood greater than 200 corresponds to a reduced $\chi^2$ of less than 10, which can be regarded as a reasonable fit to the observed TTVs.

Figure \ref{fig5} shows that, as sampling proceeds, all 15 chains reach a log-likelihood plateau, indicating that each has reached a local mode and remains there. One chain reaches a prominent global mode at around 600,000 iterations, with a log-likelihood greater than 400, corresponding to a reduced $\chi^2$ of less than 5 relative to the observations.
This chain subsequently reaches a log-likelihood of $\sim$ 480, corresponding to a reduced $\chi^2$ of $\sim$ 3, indicating a good fit. 
In this representative run, six chains reach a mode with a log-likelihood greater than 300, corresponding to a reduced $\chi^2$ of less than 7, indicating a reasonable fit. 
The remaining nine chains reach modes with  widely varying log-likelihood values, spanning levels of 200, 100, $10^{-3}$, $10^{-5}$, and $10^{-9}$.

The behavior of the parallel chains shown in Figure \ref{fig5} agrees with the illustrative example of an extreme multimodal distribution in Figure \ref{fig1}: peaks with widely different magnitudes distributed sparsely in the parameter space, as can be inferred from the final log-likelihoods of our parallel search chains. 
This is indeed a very difficult situation to address using the MCMC technique, especially in the TTVs fitting case where the parameter dimension is large. Some chains in Figure \ref{fig5} show that, after reaching a log-likelihood plateau, they remain there for a while and then increase again until they reach another plateau region with a much higher log-likelihood.
This ability to escape a local mode and move to a better one is enabled by the design of the P-Set. This representative run demonstrates that the \texttt{NEEDLES} algorithm is effective at handling such extreme multimodal distributions, as it can locate several globaly prominent  modes in a single TTVs fitting run.

\subsection{Results from the Representative Run}

\begin{figure*}[!htp]
   \centering
   \includegraphics[width=\hsize]{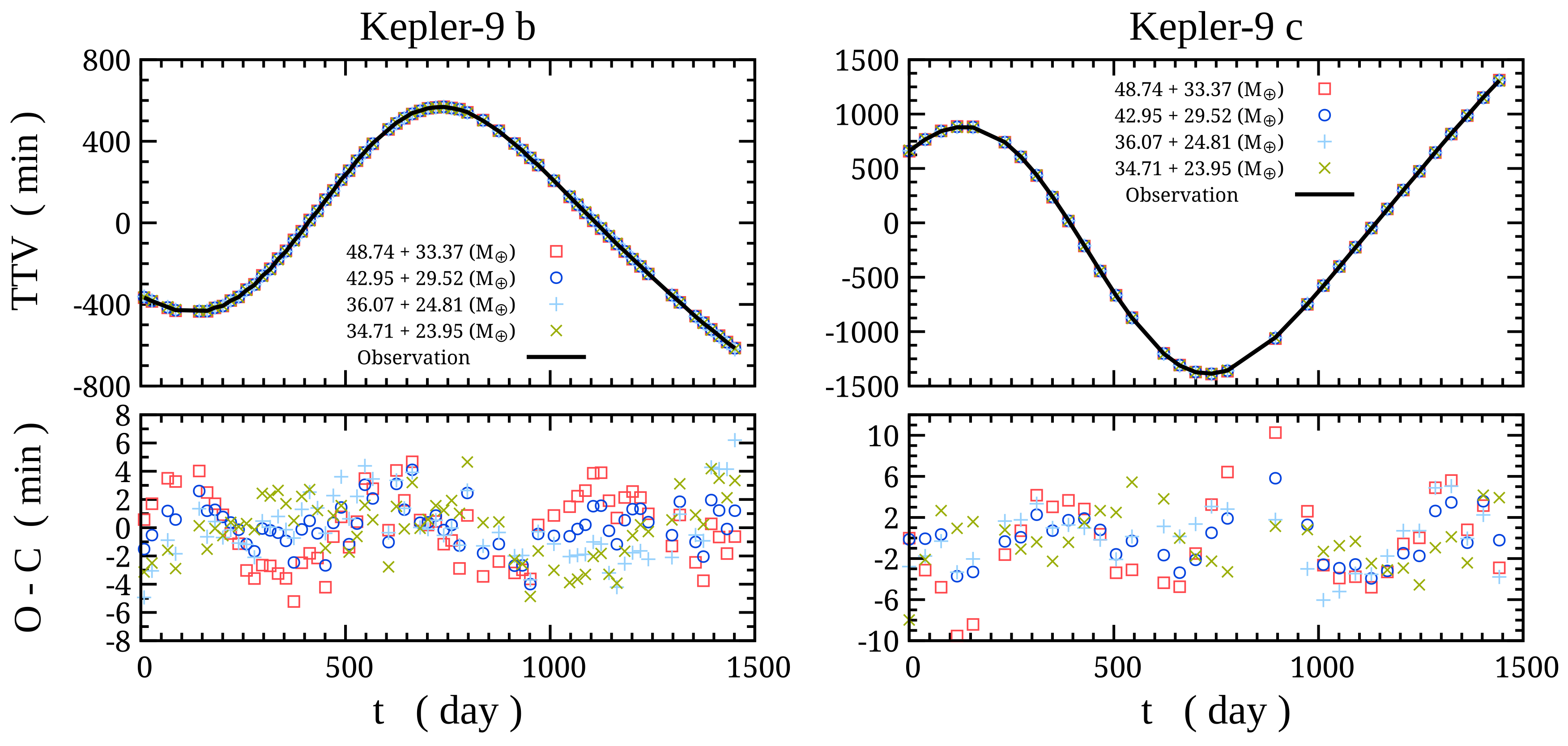}
      \caption{Theoretical TTVs for four representative modes, selected according to the four highest maximum log-likelihood values shown in Figure \ref{fig5}, are compared with the observations.  Despite exhibiting large discrepancies in planetary mass, all 4 modes reproduce the observed TTVs of the Kepler-9 system reasonably well.}
         \label{fig6}
   \end{figure*}

\begin{figure*}[!htp]
   \centering
   \includegraphics[width=0.85\hsize]{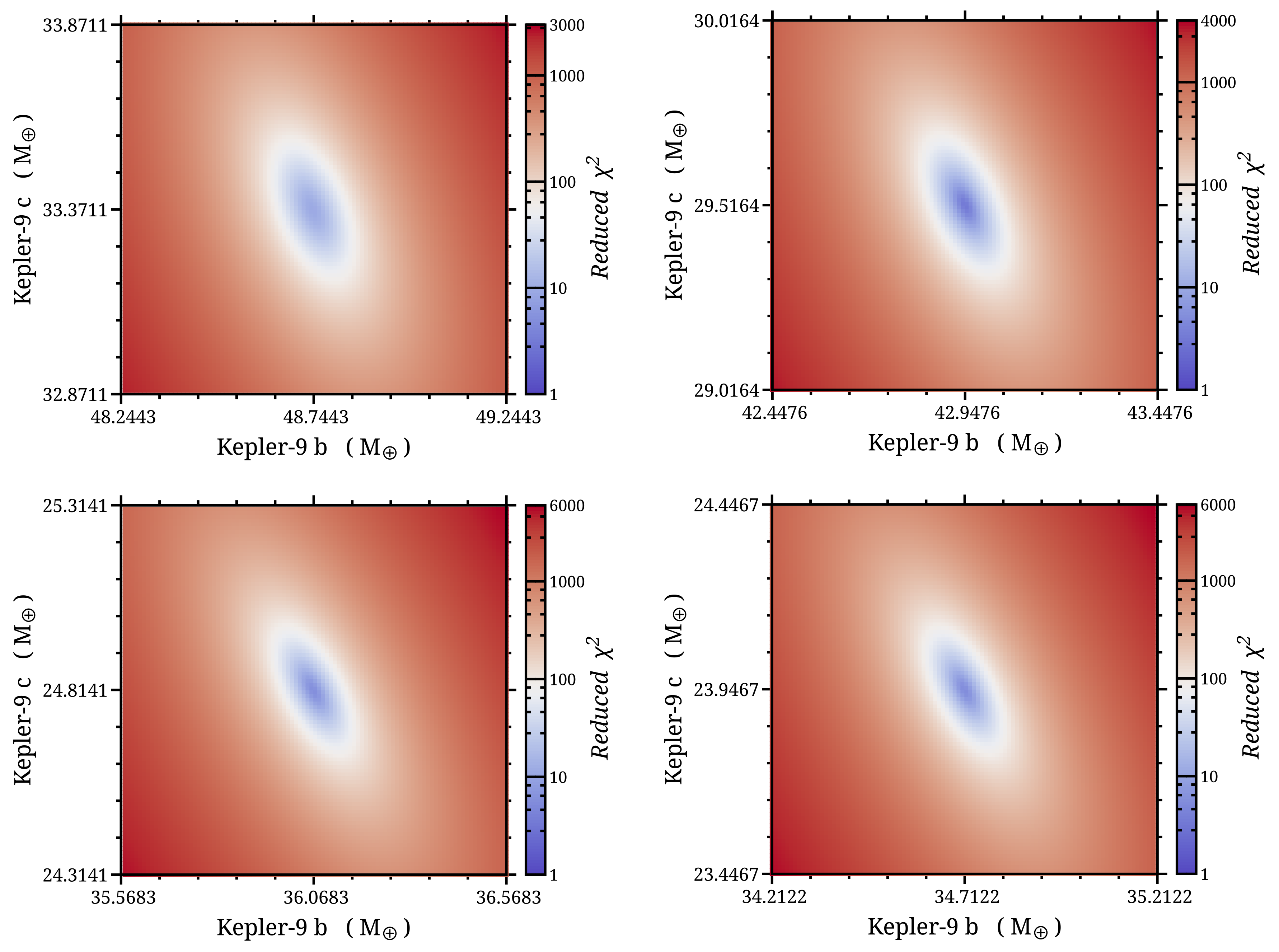}
      \caption{
      Reduced $\chi^2$  maps in the mass–mass plane around the four modes corresponding to those in Figure \ref{fig6}. The maps was constructed by fixing the remaining 11 parameters and varying the masses of Kepler-9 b and c over $\pm 0.5  M_{\oplus}$ around their mode values,
      with the reduced $\chi^2$ computed by fitting the theoretical TTVs corresponding to each mass combination in this two-dimensional parameter space to the observed TTVs.}
         \label{fig7}
\end{figure*}

The chain evolution for the \texttt{NEEDLES} fit shown in Section \ref{chainEvo} is a typical outcome in our experiments. 
Approximately 20\% of the \texttt{NEEDLES} runs locate a global mode within 1,000,000 MCMC iterations 
(excluding the scout searching stage),
while most runs recover roughly 3–6 global modes after 3,000,000 iterations.
We do not count the extra scout-searching short chains, even though their accumulated number is larger than that of the main chains, because they provide only marginal benefit. The main reason the \texttt{NEEDLES} algorithm can find several modes in a single run is its use of the P-Set.

To assess how well the modes identified in Figure~\ref{fig5} explain the observed TTVs of Kepler-9 b and c, we select the four modes with the highest fit quality among the TTVs solutions found by the 15 chains. 
Figure~\ref{fig6} compares the theoretical TTVs with the observed TTVs for the four mass combinations corresponding to these four modes.
It shows that all four mass combinations of Kepler-9 b and c associated with the four modes can reproduce the observed TTVs of Kepler-9 b and c with reasonable fitting quality; the only difference is in their residuals.
This demonstrates that the \texttt{NEEDLES} algorithm is effective at detecting multimodal, spiky peaks in the TTVs solution space.

One question is whether the modes shown in Figure \ref{fig6} are truly distinct, separated modes, or whether they arise from a loosely connected, elongated ridge of a single high log-likelihood region. 
To test this, we took a slice through the full 13-dimensional parameter space, namely the two-dimensional plane of Kepler-9 b mass versus Kepler-9 c mass. 
We fixed the remaining 11 parameters and varied the masses of Kepler-9 b and c within $\pm 0.5 M_{\oplus}$ of their mode values, computing the reduced $\chi^2$  by fitting the theoretical TTVs for each mass combination to the observed TTVs.
Figure \ref{fig7} shows how the reduced $\chi^2$ varies in the mass–mass plane around the four modes. 
This shows that changing the masses by 0.5 $M_{\oplus}$ can increase the reduced $\chi^2$ from values less than 10 to values greater than 3000, and in some cases to values greater than 6000, i.e., by roughly 2–3 orders of magnitude.
Since the separations among the top four modes in Figure \ref{fig6} all exceed 1.0 $M_{\oplus}$, the reduced $\chi^2$ in the regions between them can be 3 orders of magnitude higher than that within the modes themselves.
This involves perturbing only 2 of the 13 parameters; if all the model parameters were perturbed, the increase in the reduced $\chi^2$ in the region between the modes would be even larger.
This suggests that we have found distinct, well-separated modes in the solution space.

\subsection{Aggregating Runs and Comparing Integrators}

\begin{figure*}[!htp]
   \centering
   \includegraphics[width=\hsize]{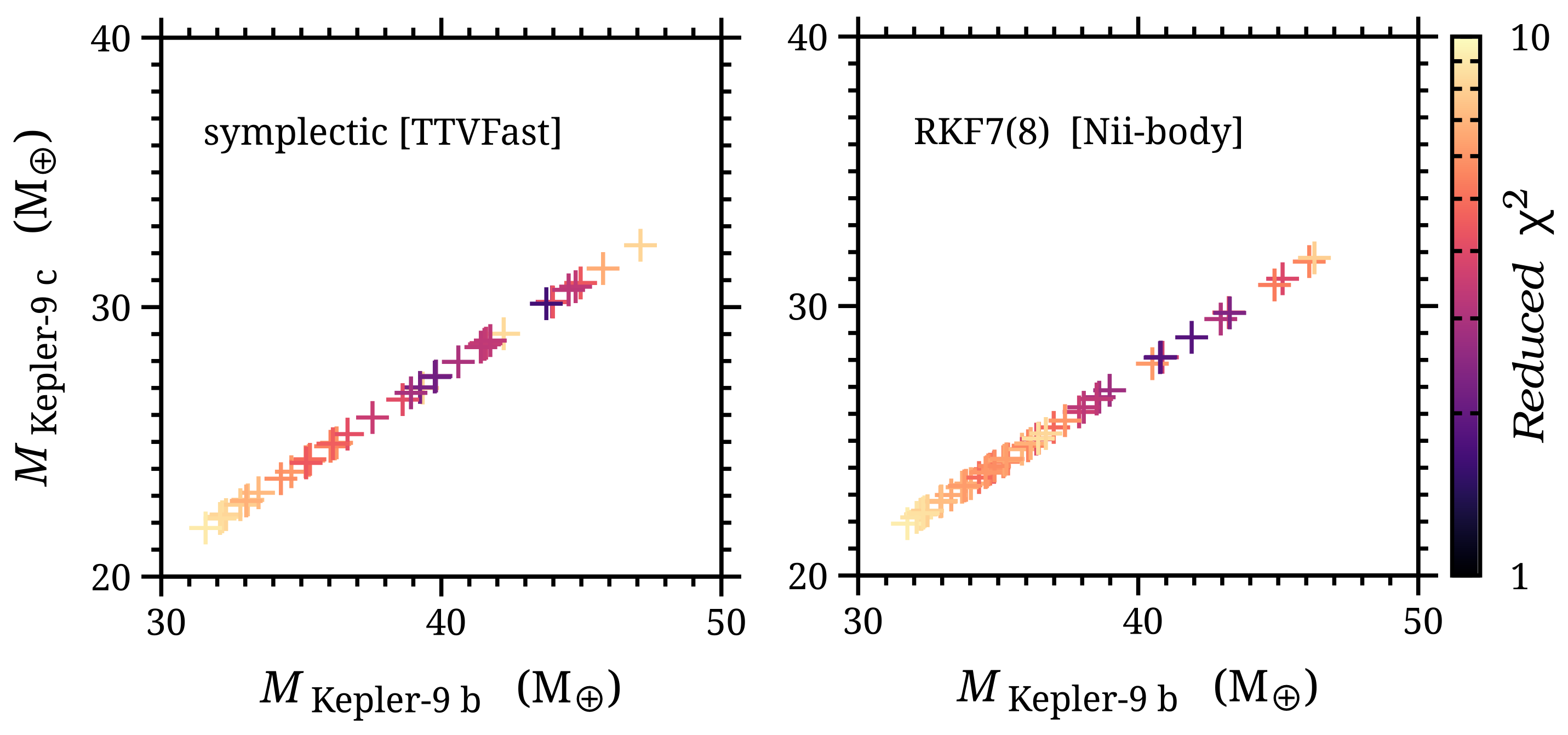}
      \caption{
      Summary of two groups of aggregated \texttt{NEEDLES}-fitting runs for the Kepler-9 system, using either a symplectic integrator (\texttt{TTVFast}) or the RKF78 integrator (\texttt{Nii-body}). The two groups differ only in the integrator used; within each group, the runs differ only in their initial random seeds.
      Both fitting groups exhibit a linear degeneracy in the planetary masses at a fixed mass ratio; only the best-fit location varies slightly within the linear ridge, owing to differences in integrator accuracy.}
         \label{fig8}
\end{figure*}

The \texttt{NEEDLES} algorithm is a stochastic algorithm; therefore, the TTVs modes found in a single run will vary with the initial random seed. In our fitting experiments for the Kepler-9 system, using 15 parallel MCMC chains, most \texttt{NEEDLES} runs located 3 to 6 modes, widely separated in planetary mass versus planetary mass space, as illustrated in Figure~\ref{fig7}. A small fraction of runs found as many as eight modes, and in a small minority of cases, no modes were found at all.

A natural question is how the aggregated results would look when using multiple runs with different initial random seeds, and how these aggregated results would change depending on the integration algorithm, as Figure~\ref{fig4} shows a notable difference between the RKF78 integrator and the symplectic integrator.
To answer this, we carried out two groups of \texttt{NEEDLES} fits using the TTVs of the Kepler-9 system: one group used a symplectic integrator (\texttt{TTVFast}), and the other used the RKF78 integrator (\texttt{Nii-body}). Each group contained 12 runs, and within each group the only difference among the runs was the initial random seed used.

Figure~\ref{fig8} summarizes the TTVs modes found by the two groups of \texttt{NEEDLES} fits. The first thing to note is that both groups exhibit a perfect linear relationship among the solutions found for the Kepler-9 TTVs, a trend that has been reported and discussed in detail in \citet{Jin2026}. 
This means that the linear degeneracy under a strict mass ratio between Kepler-9 b and c does not change with the integration algorithm used in the fitting. The difference lies in the locations of the best-fit solutions, which vary slightly within the linear ridge because of differences in integrator accuracy between the symplectic integrator (\texttt{TTVFast}; \citet{Deck2014}) and the RKF78 integrator (\texttt{Nii-body}; \citet{Jia2026}).
This comparison also demonstrates the robustness of the linear degeneracy under a strict mass ratio for the Kepler-9 system found by the aggregated fitting of \citet{Jin2026}---a phenomenon predicted by the theoretical studies of \citet{Lithwick2012}, which stated that in cases where both planets’ periods have been observationally constrained, one can determine their mass ratio from the TTVs amplitudes but not their individual masses.

\section{Unimodal Target: RV Fitting}

\label{sec:rv}

The TTVs fitting example demonstrates the effectiveness of the \texttt{NEEDLES} algorithm in exploring extremely multimodal, spiky modes in high-dimensional distributions---
a task that the previous APT-MCMC algorithm implemented in \texttt{Nii-C} \citep{Jin2024} failed to accomplish.
However, in most astronomy and astrophysics applications, we typically deal with posteriors that exhibit one prominent global mode rather than the strong multi-modality seen in TTVs problems. 
In such cases, the \texttt{NEEDLES} algorithm offers a distinct advantage: its parallel independent chains can readily locate the same global mode. 
This parallel behavior then enables enables straightforward computation of the Gelman-Rubin criterion (GRC) by summarizing the results across these parallel independent chains \citep{Gelman1992,Jin2022}.

\begin{table}[!htbp]
\centering
\caption{Prior distributions for the orbital parameters used in fitting the RV data of 51 Pegasi b.}
\label{tab:rv8-prior-settings}
\begin{tabular}{lccc}
\hline
Parameter & Prior & Min & Max \\
\hline
\(P\) (days) & Uniform & 3.0 & 5.0 \\
\(K\) (\(\mathrm{m\,s^{-1}}\)) & Uniform & 45.0 & 60.0 \\
\(\lambda\) (rad) & Uniform & 0 & \(2\pi\) \\
\(h=\sqrt{e}\sin\omega\) & Uniform & -1.0 & 1.0 \\
\(k=\sqrt{e}\cos\omega\) & Uniform & -1.0 & 1.0 \\
\hline
\end{tabular}
\label{tab:rvprior}
\tablefoot{The parameters \(h\) and \(k\) are sampled
subject to the joint constraint \(h^2+k^2<1\), ensuring that the recovered eccentricity satisfies \(e<1\).
}
\end{table}

\begin{table*}
\begin{adjustwidth}{-0.5cm}{} 
\caption[]{Mean posterior values and their GRC for the orbital parameters of 51 Pegasi b, derived from 8 independent parallel chains of a single \texttt{NEEDLES} run fitted to the RV data.} 
\tiny
\begin{tabular}{cccccccccc}
\hline
\hline
    Parameter & run0 & run1 & run2 &run3 &run4 &run5 &run6 &run7 & GRC \\
    $P ({\mathrm {days}})$ & 4.2308$\pm$3.9E-5 & 4.2308$\pm$4.0E-5 & 4.2308$\pm$3.9E-5 & 4.2308$\pm$4.0E-5 & 4.2308$\pm$3.8E-5 & 4.2308$\pm$3.7E-5 & 4.2308$\pm$3.9E-5 & 4.2308$\pm$3.7E-5 & 1.017 \\
    $K$ (m/s)  & 55.75$\pm$0.49 & 55.07$\pm$0.32 & 55.56$\pm$0.37 & 56.33$\pm$0.44 & 55.86$\pm$0.38 & 55.39$\pm$0.34 & 55.98$\pm$0.39 & 56.13$\pm$0.24 & 1.477 \\
    $\lambda$ (rad) & 2.726$\pm$0.012 & 2.727$\pm$0.012 & 2.725$\pm$0.012 & 2.724$\pm$0.011 & 2.725$\pm$0.011 & 2.726$\pm$0.011 & 2.728$\pm$0.012 & 2.725$\pm$0.011 & 1.008 \\    
    $ \sqrt{e}sin(\omega) $ & 0.054$\pm$0.065 & 0.061$\pm$0.056 & -0.031$\pm$0.031 & 0.049$\pm$0.043 & 0.103$\pm$0.045 & 0.081$\pm$0.018 & 0.033$\pm$0.047 & 0.042$\pm$0.058 & 1.295 \\  
     $ \sqrt{e}cos(\omega) $ & -0.019$\pm$0.056 & 0.025$\pm$0.077 & -0.041$\pm$0.039 & -0.002$\pm$0.072 & 0.060$\pm$0.031 & 0.057$\pm$0.038 & 0.067$\pm$0.047 & 0.037$\pm$0.064 & 1.236  \\
\hline
\end{tabular}
\label{tab:rv}
\end{adjustwidth}
\end{table*}
\normalsize

Here we apply the \texttt{NEEDLES} algorithm to fit the RV data of 51 Pegasi b, the first exoplanet discovered around a solar-type star \citep{Mayor1995}. We use the Lick RV time series archived by the NASA Exoplanet Archive, associated with the nearby-exoplanet catalogue \citep{Butler2006}. Table \ref{tab:rvprior} lists the prior distributions adopted for the orbital parameters in the RV fit of 51 Pegasi b.
We use the same RV model as \citet{Jiao2026}, who tested the efficiency of different sampling algorithms, except that here we employ the \texttt{NEEDLES} algorithm instead.

For the fitting, we ran \texttt{NEEDLES} with 8 parallel independent chains. The P-Set was predefined as the following ratios of the prior range for each parameter: 0.01, 0.002, 5e-5, 3e-6, 3e-7, 1e-7, 3e-8, 1e-8.
Although the parallel chains quickly locate the RV modes, the GRC values calculated for the five model parameters do not clearly indicate convergence, especially for the RV semi-amplitude $K$. We therefore increase the total number of MCMC iterations to 20,000,000.
The first 1,000,000 iterations were performed in the parallel oscillating proposals phase using the predefined P-Set.
After these iterations, all parallel chains reach the same RV mode, and the sampler switched to the auto-tuning phase.
We stopped the auto-tuning phase at 5,000,000 iterations, discarded the first 5,000,000 iterations as burn-in, and computed the GRC using the eight parallel chains to check global convergence.

Table \ref{tab:rv} lists the sampling results from the 8 parallel independent chains in a single \texttt{NEEDLES} run. The orbital period $P$ exhibits excellent convergence with a GRC of 1.017. Similarly, the mean longitude $\lambda$ (defined as $\omega$ + $M_{0}$, where $\omega$ is the argument of periastron and $M_{0}$
 is the mean anomaly at the reference epoch) yields a GRC of 1.008, also indicating very good convergence. 
 The transformed eccentricity components $\sqrt{e}sin(\omega)$ and  $\sqrt{e}cos(\omega)$ show GRC values of 1.295 and 1.236, respectively, suggesting only moderate convergence. 
 The RV semi-amplitude $K$ has a higher GRC of 1.477, indicating that the chains have not fully mixed. This implies that convergence for $K$ remains questionable and that even longer MCMC runs  are necessary.

As demonstrated by the RV fitting example, the \texttt{NEEDLES} algorithm remains an important algorithm and highlights a valuable application for the majority of problems that intrinsically correspond to unimodal posteriors. 
It serves as an excellent search engine for locating the global mode using multiple independent parallel chains.
More valuably, its parallel independent chains can be directly used for convergence diagnostics via between-chain checks---determining whether the parallel chains reached the same posterior mode. Further, we can calculate the GRC from the parallel independent chains and hence obtain evidence of convergence from a single run of \texttt{NEEDLES} sampling. This allows convergence diagnostics to be assessed efficiently within a single run, offering significant benefits for real-world MCMC sampling applications, including parameter estimation, statistical inference, and related tasks.

%%%%%%%%%%%%%%%%%%%%%%%%%%%%%%%%%%%%%%%%%%%%%%%%%%%%%%%%%%%%%%
\section{Summary}
\label{concl}

\texttt{NEEDLES} designs a parallel search algorithm that permutes proposals of different sizes from a predefined P‑Set and periodically swaps these proposal sizes between parallel chains. As shown by \citet{Jin2024}, the sensitivity of posteriors to different model parameters can vary by several orders of magnitude. Thus, the oscillating‑proposal technique implemented by \texttt{NEEDLES} alternately explores the sensitivity ranges of different parameters, 
thereby alternately exploring modes within different effective search ranges for different parameters.
This technique can explore the vicinity of a local mode in detail while still being able to escape that mode when another prominent mode is found.

In our experiments fitting the TTVs of Kepler-9 b and c, a single \texttt{NEEDLES} run typically identifies $\sim$ 3-6 modes at widely separated locations within the global parameter space. 
This experiment demonstrates that \texttt{NEEDLES} is effective and efficient in recovering multiple prominent solutions in a single MCMC sampling run---an ability that is necessary in TTV fitting applications due to the intrinsically extremely separated, spiky multimodal posterior peaks.

As a result, \texttt{NEEDLES} serves as an effective tool to address the challenge of sampling extremely multimodal, spiky target distributions in high-dimensional spaces, which is typically encountered when investigating posterior distributions in TTV fitting.
In this scenario, it can find multiple modes in a single run, making it an efficient tool for studying the statistical distribution of global modes. 
However, given the stochastic nature of the \texttt{NEEDLES} algorithm, caution is warranted when drawing conclusions about the posterior;  results from multiple runs should be collected to obtain a more accurate and thorough characterization of the posterior for extremely multimodal targets.

The \texttt{NEEDLES} algorithm also offers a promising approach for sampling unimodal target distributions. 
By providing efficient parallel searching engines for locating the global mode with multiple independent chains, it allows us to summarize and compare the sampling results across all independent chains and simultaneously compute the GRC directly from a single \texttt{NEEDLES} run. 
This integration of mode-finding and convergence diagnostics enhances both computational efficiency and statistical robustness in parameter estimation.

In the RV fitting test case using 51 Pegasi b, the parallel independent searching chains of a single \texttt{NEEDLES} run successfully located the same global mode and simultaneously calculated the GRC of the orbital parameters, demonstrating that \texttt{NEEDLES} can perform both mode-finding and convergence diagnostics concurrently.

We further argue that the \texttt{NEEDLES} algorithm is necessary for TTV fitting, as we posit that extremely multimodal posteriors may be common in TTV fitting.
Our work in preparation focusing on single-TTV systems---in which only one planet has been detected with TTVs and is therefore used to infer a potential hidden planet---also exhibits highly multimodal posteriors. For example, we find that Kepler-88 and KOI-419 both yield many good solutions at the specific orbital locations proposed by \citet{Lammers2026}, and the derived planetary masses can vary by an order of magnitude.
Since the current paper primarily introduces the algorithm and code, we defer the TTV fitting results for additional systems to follow-up papers.

In general, \texttt{NEEDLES} upgrades the previous \texttt{Nii-C} code \citep{Jin2024} by providing a better parallel search engine (specially designed for extremely multimodal distributions) and incorporating GRC convergence diagnostics within a single MCMC run. As such, it is well suited for parameter estimation and statistical inference across a wide range of high-dimensional sampling problems.

%%%%%%%%%%%%%%%%%%%%%%%%%%%%%%%%%%%%%%%%%%%%%%%%%%%%%%%%%%%%%%
\begin{acknowledgements}
We thank the anonymous referee for their constructive comments that have substantially improved the quality of this article.
S.J. acknowledges support from the National Natural Science Foundation of China (No. 11973094) and the Incubation Program of Anhui Normal University (2023GFXK153). D.W. acknowledges support from the National Natural Science Foundation of China (No. 12573076). 

\end{acknowledgements}

% Please note that we have included the references below in
% order to compile the document, but we ask you to:

%\FloatBarrier %\usepackage{placeins}
%\clearpage
\bibliographystyle{aa}
\bibliography{aa}

\end{document}